\documentclass[pdflatex,sn-mathphys-num]{sn-jnl}

\usepackage{graphicx}%
\usepackage{multirow}%
\usepackage{amsmath,amssymb,amsfonts}%
\usepackage{amsthm}%
\usepackage{mathrsfs}%
\usepackage[title]{appendix}%
\usepackage{xcolor}%
\usepackage{textcomp}%
\usepackage{manyfoot}%
\usepackage{booktabs}%
\usepackage{tabularx}%
\usepackage{algorithm}%
\usepackage{algorithmicx}%
\usepackage{algpseudocode}%
\usepackage{listings}%

\theoremstyle{thmstyleone}%
\theoremstyle{thmstyletwo}%

\theoremstyle{thmstylethree}%

\newcommand{\ar}{\renewcommand{\arraystretch}{1.3}} 
\DeclareMathAlphabet{\bb}{U}{msb}{m}{n}      \gdef\R{\bb R}

 \DeclareMathOperator{\spin}{{\bf
Spin}}

\DeclareMathOperator{\SO}{SO}\DeclareMathOperator{\SU}{SU}

\newcommand{\sA}{{\sf A}}

\newcommand{\sL}{{\sf L}}

\newcommand{\bsT}{{\boldsymbol{\sf T}}}

\newcommand{\bsL}{{\boldsymbol{\sf L}}}
\newcommand{\bsK}{{\boldsymbol{\sf K}}}
\newcommand{\bsJ}{{\boldsymbol{\sf J}}}
\newcommand{\bsS}{{\boldsymbol{\sf S}}}
\newcommand{\bsQ}{{\boldsymbol{\sf Q}}}
\newcommand{\bsP}{{\boldsymbol{\sf P}}}

\newcommand{\fK}{\mathfrak{K}}

\newcommand{\cl}{C\kern -0.2em \ell}

\newcommand{\ld}{\left[}
\newcommand{\rd}{\right]}
\newcommand{\lf}{\left\{}
\newcommand{\rf}{\right\}}

\begin{document}

\title[Article Title]{The Periodic System: From Two to Four Dimensions}


\author*[1]{\fnm{V.~V.} \sur{Varlamov}}\email{vadim.varlamov@mail.ru}



\affil*[1]{\orgdiv{Department of Applied Mathematics}, \orgname{Siberian State Industrial University}, \orgaddress{\street{Kirova 42}, \city{Novokuznetsk}, \postcode{654007}, \state{Kemerovo Region}, \country{Russian Federation}}}




\abstract{From a historical perspective, the development of graphical representations in understanding the structure of the periodic system of chemical elements is examined, starting with two-dimensional models and progressing to a group-theoretic model defined in four dimensions. Three stages in the construction of models are identified: 1) models based on the principle of increasing atomic weight (the original tabular representations by Mendeleev and Meyer, spiral and pyramidal models, some helical models); 2) models based on the order structure of quantum numbers (the models by Haenzel and Finke); 3) group-theoretic models, which are also based on the order structure of quantum numbers, determined by the Lie algebra of the conformal group and its extensions. It is shown that the need to include spin, understood as a fourth degree of freedom on an equal footing with the other three quantum numbers, leads to a four-dimensional generalization. The proposed model incorporates all the qualitative characteristics of the models of the second and third stages and, in essence, marks the beginning of a new fourth stage in understanding the structure of the periodic system.}




\maketitle

\section{Introduction}\label{sec1}
Historically, it has been the case that the graphical representation of the periodic law is of great importance. The graphical aspect is extremely important, since the periodic law is first presented in its well-known tabular form. It is no coincidence that the periodic table is called the icon of chemistry \cite{Schwarz}. The original tables of Mendeleev and Meyer, in addition to providing a clear visual image, indicate the distribution of chemical elements according to periods, groups, and subgroups, and also contain information about the relationships between homologous elements, which allowed D.I. Mendeleev to predict elements that were new at that time (gallium and germanium) --- a striking demonstration of the predictive power of the periodic law \cite{Scerri}. However, even in the early years after the appearance of the periodic table (1869), attempts began to go beyond the limitations of a two-dimensional tabular representation. Thus, in 1882, Bayley's pyramidal model appeared, which was later refined by J. Thomsen (1895) and N. Bohr (1922). Moreover, earlier than Mendeleev's and Meyer's tables, helical and spiral models appeared (``telluric helix'' by Chancourtois (1862) and Hinrichs' spiral (1867)).

The main feature of the models listed above (tabular, pyramidal, spiral and helical) is the construction of a system of chemical elements depending on the increase in atomic weight. However, quantum mechanics and the first construction of the quantum mechanical model of the atom (the Bohr model) led to the understanding that the main structural characteristic of the periodic law is not a linear increase in atomic weight, but a structure determined by the order of quantum numbers. One of the first people to realize this was the German mathematician Gerhard Haenzel. In the introduction to the article \cite{Haenzel}, Haenzel writes: ``Previous ideas about the periodic table of elements as tables with horizontal and vertical rows and columns (Meyer-Mendeleev) or with connecting lines between related elements no longer correspond to the current understanding of the systematics of the elements, because they do not agree with the results of wave mechanics and their conclusions, which fairly reflect the chemistry and physics of the periodic system. Based on the elementary geometric configuration of concentric regular polygons, a multilayer plane is obtained on which these polygons with an odd number of angles are distributed in such a way that each polygon is surrounded by the contour of the previous one. This plane, which thus originates from one of the first objects of geometry, turns out to be a suitable carrier for a system of chemical elements, since its structure and topology fully correspond to the theorems governing this system''. In 1943, Wilhelm Finke, in an article \cite{Finke}, presented a system of Haenzel circles and rings in space. The three-dimensional Finke system, like a screw in relation to a spiral in systems constructed according to increasing atomic weight, provides an additional means of expressing analogies in properties (Bayley-Thomsen-Bohr lines). However, a common disadvantage of the Haenzel and Finke systems is the artificial representation of the fourth quantum number $s$ (spin) as two points on transversals.

Immediately after D.I. Mendeleev's discovery of the periodic system of chemical elements, attempts began to be made to mathematically describe (mathematize) the periodic law (for the history of the issue, see \cite{Heik,Nova}). It is not surprising that the most suitable mathematical structure for describing the phenomenon of periodicity, i.e. repeatability (cyclicity), turned out to be the theory of groups. Group-theoretic methods for studying the periodic system were proposed independently by several authors in the early 1970s. In 1971, the work of Y.B. Rumer and A.I. Fet appeared \cite{RF71}, in which striking similarities were noted between the structure of the system of chemical elements and the structure of the energy spectrum of the hydrogen atom\footnote{Erwin Madelung was the first to use the ``hydrogen'' quantum numbers $n$, $l$, $m$, $s$ to number the elements of the periodic system. Madelung called the resulting classification of elements ``empirical'' because he could not connect it with the Bohr model. Apparently, it was precisely because of the lack of theoretical justification at that time (1936) that he published it as a reference material in \cite{Mad68}. When considering the history of the Madelung rule ($n+l,n$), many priority questions arise. As Ostrovsky  notes \cite{Ost01}, it is difficult to trace the origin of this rule, which looks like a kind of scientific folklore. So, in 1930 V. Karapetoff \cite{Kar30} used this rule to predict transuranic elements up to and including $Z=124$.}. This similarity is explained in \cite{RF71} within the framework of the Fock representation $F$ \cite{Fock35} for the spinor group $\spin(4)$ (the twofold covering of the group $\SO(4)$). However, the main disadvantage of the description in \cite{RF71} is the reducibility of the representation $F$, which did not allow us to consider the system as ``elementary'' in the sense of group dynamics. In 1972, Konopelchenko \cite{Kon72} extended the Fock representation $F$ to the representation $F^+$ of the conformal group thereby eliminating the above drawback. In the same 1972, Barut's article \cite{Bar72} appeared on the group structure of the periodic system within the conformal group $\SO(4,2)$. Barut introduced the quantum numbers\footnote{In order not to be biased against the quantum numbers $n$, $l$, $m_l$ and $m_s$ of the mechanical (planetary) Bohr model describing hydrogen-like systems, Barut intentionally introduced the symbols $\nu$, $\lambda$, $\mu_\lambda$ and $\mu_\sigma$, which primarily have a group-theoretic (not mechanical) meaning, although their range of variation is the same as the ``hydrogen'' quantum numbers. Ostrovsky similarly distinguishes between ordinary (``hydrogen'') quantum numbers and abstract $\SO(4,2)$-symbols, denoting the latter with a tilde sign: $\tilde{n}$, $\tilde{l}$, $\tilde{m}_l$, $\tilde{m}_s$ \cite{Ostr96}. This symbolism is intended to emphasize the holistic interpretation of the group-theoretic approach, in contrast to the mechanical reductionism of the Bohr model, in which quantum numbers correspond to the radial and orbital movements of the ``constituent parts'' of the atom, with the exception of the quantum number $m_s$, which, as is known, has no classical analogue, which once again indicates the palliative nature of the Bohr model.} $\nu$, $\lambda$, $\mu_\lambda$, $\mu_\sigma$ of the group $\SO(4,2)$ in order to consider chemical elements as different \textit{states} of \textit{a single quantum system}, which, in turn, is considered as a kind of superparticle. Following a suggestion made later by Wulfman \cite{Wulf78} in 1978, this pseudoparticle, whose spectrum is an atomic supermultiplet, will be designated by the name \textit{baruton}. Barut represents various states (or elements) by ket-vectors $\mid\alpha\rangle$, $\mid\beta\rangle$, $\mid\gamma\rangle$, $\ldots$, which form the basis of an infinite-dimensional Hilbert space. Within the framework of the group-theoretic description, various chemical elements are considered as \textit{structureless} particles, while it is assumed that atoms are \textit{non-composite}, and therefore their internal dynamics can be ignored\footnote{``Structureless'' here should not be understood as the absence of any structure at all. First of all, this means the denial of the structure of the reductionist plan in the form of mechanical models (the Rutherford-Bohr planetary model), introduced, as Heisenberg said, from the ``repertoire of classical physics'', i.e. models adequate at the level of macrophysics, but losing their meaning and obscuring the essence of the matter when they are transferred to the micro level.}.

The main purpose of this article is to consider the evolution of representations of the periodic table, starting from two-dimensional models to a four-dimensional representation. In section 2, two-dimensional models are considered. Almost all two-dimensional models (with the exception of the Haenzel model) are based on the principle of increasing atomic weight. Of the vast variety of models, we will limit ourselves to considering only those models that are relevant for further four-dimensional generalization. Such models in the case of two dimensions are the left-step Janet table, the Bayley-Thomsen-Bohr pyramidal models, and the Haenzel Polygonfl\"{a}che.  Following the same principle, in section 3, three-dimensional models are considered: the three-dimensional Finke system and the group-theoretic model based on the conformal group in the ``hydrogen'' implementation of Barut. In section 4, a four-dimensional generalization of the conformal model is given in the framework of the weight diagram of the algebra $\mathfrak{so}(4,4)$.

\section{Two-dimensional models}
Two-dimensional models contain the greatest variety of graphical representation of the periodic system. Thus, in Mazurs's book \cite{Mazurs} (see also \cite{Spronson,Scerri}), more than 700 different graphical representations of the periodic system are presented. It should be noted that the number and variety of spiral models significantly exceed all other two-dimensional representations. In this section, we will limit ourselves to considering only those two-dimensional models that are of significant importance for the subsequent discussion.

\subsection{The Janet spiral, 1929}
\begin{figure}[h] %
\centering
\includegraphics[width=10cm]{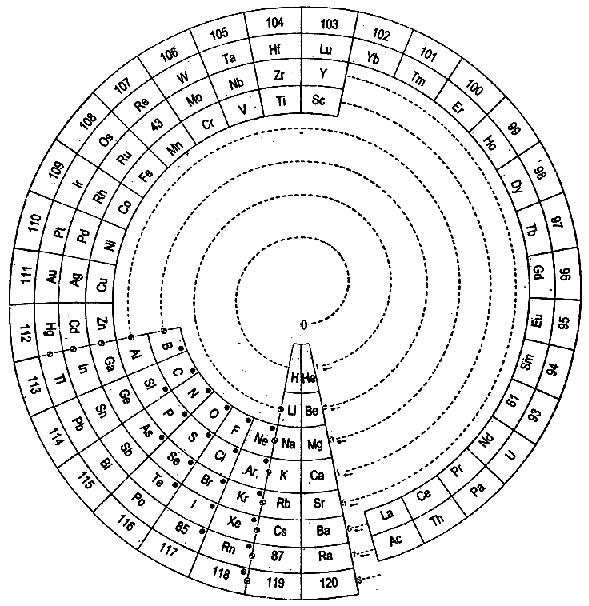}\\
\caption{The Janet spiral (1929).}
\label{pic_JanetSpiral}
\end{figure}

Charles Janet, a French engineer and geologist, wrote six articles on chemistry and the periodic table at the age of 77 \cite{Stewart}. In these articles, Janet discovered the $n+l$ rule six years before Madelung, and anticipated the expansion of the periodic table by means of the actinide group 16 years before Seaborg. Janet's main contribution is his left-step periodic table (LSPT), which represents the periodic table as a collection of four nested cylinders. On the surface of each cylinder, the elements are arranged in a spiral line (by analogy with the ``Telluric screw'' of Chancourtois in 1862). Next, by projecting the cylinders onto a plane, Janet obtains a spiral (see Figure \ref{pic_JanetSpiral}).

This spiral diagram (Figure \ref{pic_JanetSpiral}) looks like a long diagram constructed in the form of a disk.
\begin{figure}[ht] %
\centering
\vspace{-0.5cm}
\includegraphics[width=\textwidth]{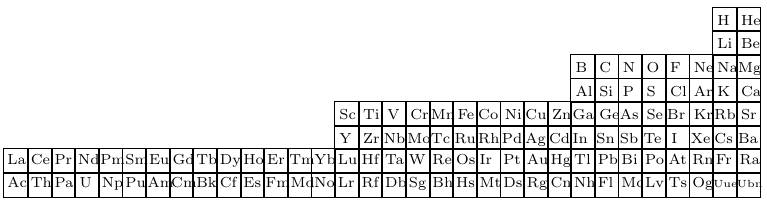}\\
\caption{Janet left-step periodic table (1929).}
\label{pic_Janet_Table}
\end{figure}
It should be noted that the Janet spiral was not the first of a wide variety of spiral models of the periodic table. The unfolding of this spiral leads to the left-step Janet table shown on Figure \ref{pic_Janet_Table}, thereby establishing a connection with the pyramidal models of the periodic table.

\begin{figure}[ht] %
\centering
\includegraphics[width=10cm]{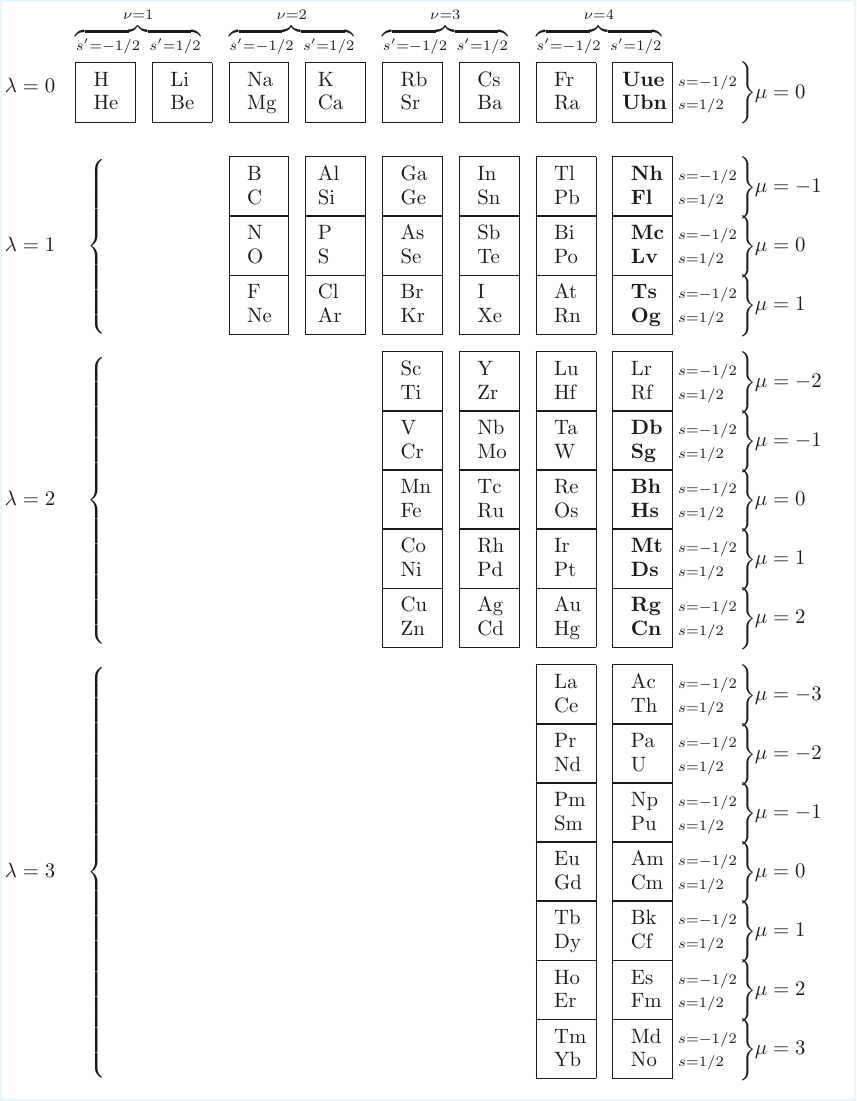}\\
\caption{The periodic table in the form of the basic representation $F^+_{ss^\prime}$ of the Fet group $\SO(4,2)\otimes\SU(2)\otimes\SU(2)^\prime$.}
\label{pic_MTable}
\end{figure}

We see the same Janet table in the pioneering work of Yu.B. Rumer and A.I. Fet \cite{RF71}, devoted to the group-theoretic description of the periodic table (see also \cite{Fet16,Var1801}). Only now this table is rotated by $90^\circ$ and is accompanied by the notation of the corresponding quantum numbers of the conformal group (see Figure \ref{pic_MTable}). Rumer and Fet do not mention the Janet table anywhere, apparently it was unknown to them, and they came to this form of the periodic table independently as a result of studying the group properties of the periodic table. The 8-periodic expansion (Seaborg table) of the periodic system (see Figures 1--2 in \cite{Var1802}), as well as the 10-periodic expansion (see Figure 1 in \cite{Var1901}) can be represented in the same form (Janet's left-step table).

\subsection{Pyramidal models}
Pyramidal models of the periodic table have a long history. So, in 1882, Thomas Bayley introduced the first pyramidal model. The Bayley system makes a clear distinction between main groups and subgroups and leaves empty spaces for rare earth metals. The connecting lines indicate that properties similar to those of the elements of the first two periods can be found in the elements of both the main and auxiliary groups.

\begin{figure}[ht] %
\centering
\includegraphics[width=8cm]{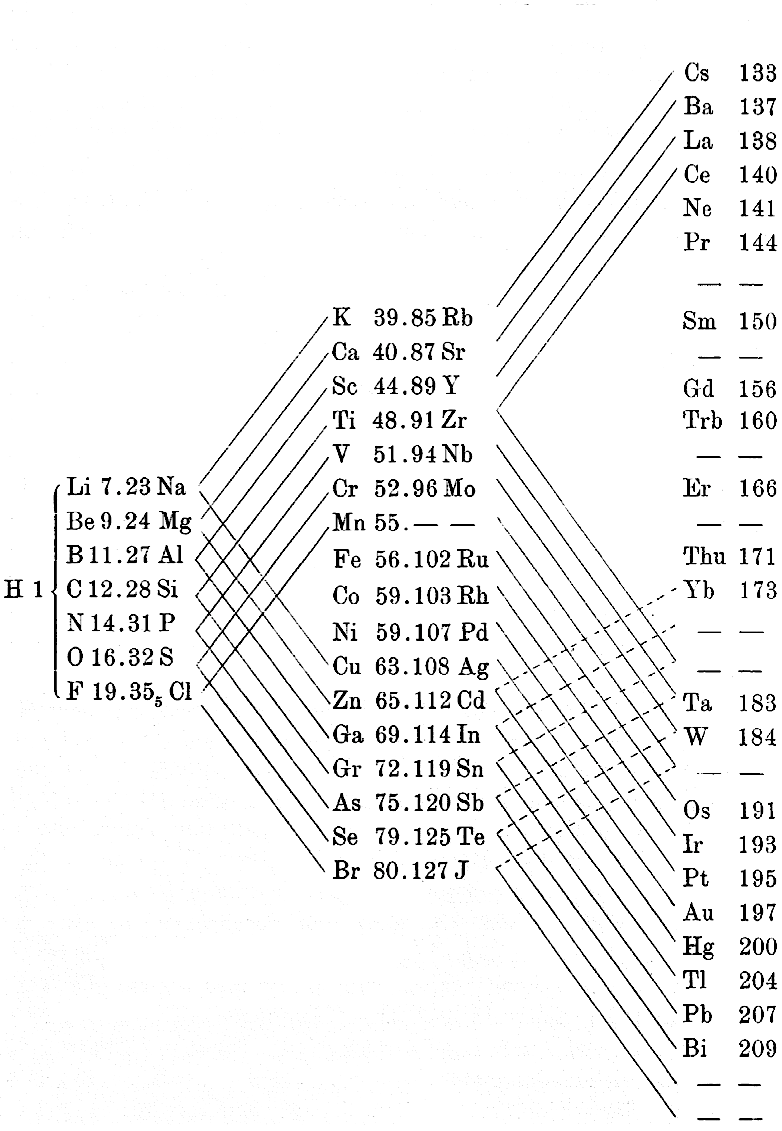}\\
\caption{Thomsen pyramidal model (1895).}
\label{pic_Thomsen}
\end{figure}

Further, in 1895, H.P.J. Thomsen, professor of chemistry at the University of Copenhagen, introduced the following pyramidal model of the periodic table (see Figure \ref{pic_Thomsen}).
Van Spronsen \cite{Spronson} calls Thomsen's model almost perfect at the time of 1895. It is easy to see that this model is very similar to Bayley's model, from which Thomsen eliminated most of the shortcomings.

In 1922, Niels Bohr presented his pyramidal model of the periodic table, which can be described as the final stage of a series of Bayley and Thomsen systems \cite{Aufbau}. The Bohr pyramid is just a modern form (at the time of 1922) of the Thomsen system: all elements have their places, and there are free places only for undiscovered elements. Bohr left fourteen places vacant for the second group of rare earth metals, without starting with thorium.

\begin{figure}[ht]
\centering
\vspace{-0.5cm}
\includegraphics[width=\textwidth]{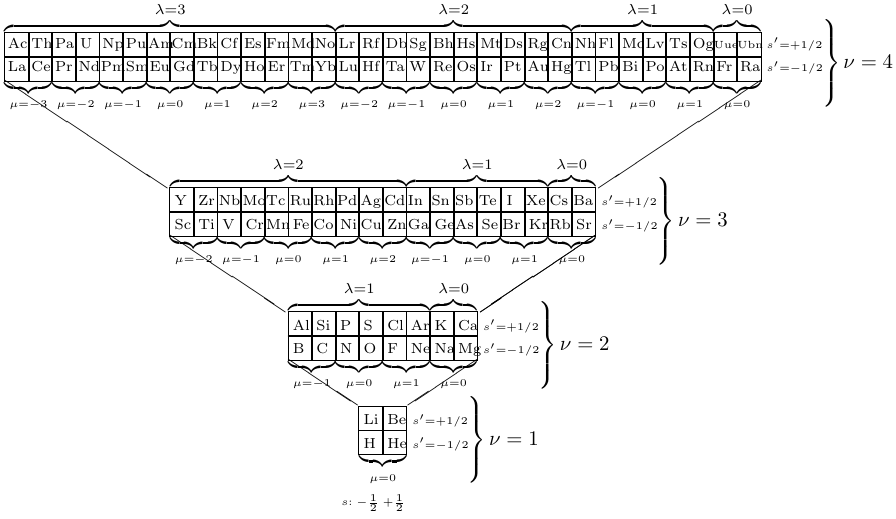}\\
\caption{The Janet table in pyramidal form.}
\label{pic4}
\end{figure}

Figure\,\ref{pic4} shows the Janet table in a pyramidal form, where the cells of the table (chemical elements) are accompanied by the quantum numbers of the Fet group (the first Fet basis). It can be seen from the figure that the horizontal (spin) doubling corresponds to the double splitting of the $\mu$-components of the $\lambda$-multiplets.

\subsection{Haenzel Polygonfl\"{a}che}\label{sec2}
\begin{figure}[ht] %
\centering
\includegraphics[width=12cm]{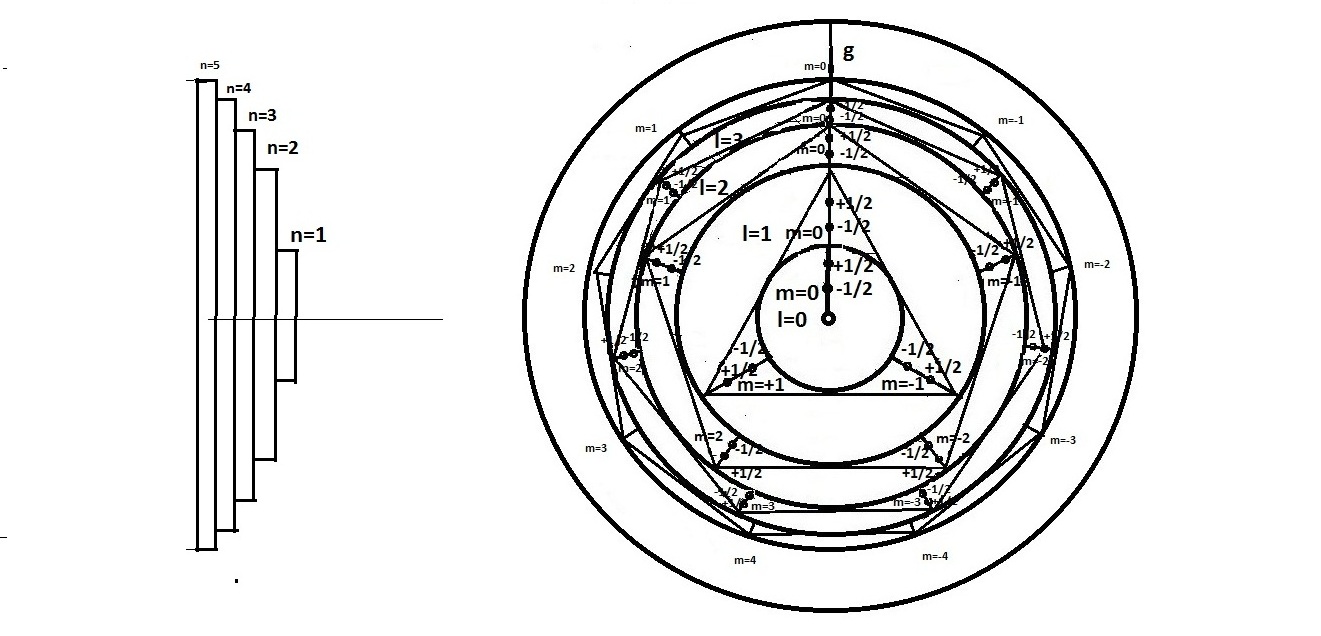}\\
\caption{Haenzel circles and rings.}
\label{pic8}
\end{figure}

The main idea of the article \cite{Haenzel} is the arrangement of the chemical elements of the periodic table according to the quantum numbers $n$, $l$, $m$ and $s$, which Haenzel designates $n_1$, $n_2$, $n_3$ and $n_4$. Next, we will adhere to the standard notation $n$, $l$, $m$, $s$. As is known, the ranges of variation of quantum numbers are as follows:
\begin{eqnarray}
n&=&1,\;2,\;3,\;\ldots,\;\nu,\;\ldots,\nonumber\\
l&=&0,\;1,\;2,\;\ldots,\;n-1,\nonumber\\
m&=&0,\;\pm 1,\;\pm 2,\;\ldots,\;\pm (n-1),\nonumber\\
s&=&-1/2,\;+1/2.\nonumber
\end{eqnarray}
The general scheme of the structure of Haenzel sheets and rings is shown in Figure \ref{pic8}.
In Figure \ref{pic8}, a row of superimposed flat sheets (circles) is numbered from bottom to top: $n=1,2,3\ldots,\nu,\ldots$. All sheets contain a single circle, the area of which is indicated by $l=0$, and a semi-direct $g$ with the direction $m=0$. The unit circle of the lowest sheet $n=1$ is cut along its edge and attached to the sheet $n=2$ located above it, so that you can exit the area $n=1$, $l=0$ only by climbing onto the sheet $n=2$. On this sheet, the unit circle $n=2$, $l=0$ is inscribed in an equilateral triangle (with an angle lying on $g$). The area of the ring between the unit circle and the circle described around the triangle is denoted by $l=1$. Three transversals (transverse lines) to the corners are marked in it: $m=0,\pm 1$. The outer edge of the ring $l=1$ is attached to the plane $n=3$. It contains a single circle $l=0$, the first circular ring $l=1$ with triangular transversals $m=0,\pm 1$ and the second circular ring $l=2$ with pentagonal transversals $m=0,\pm 1,\pm 2$. The outer edge of the ring $l=2$ is connected to the plane $n=4$, etc. In general, the sheet $n=\nu$ contains circular rings $l=0,1,2,\ldots,\nu-1$ and the transversals contained therein $m=0,\pm 1,\pm 2,\ldots,\pm(\nu-1)$.

According to Figure \ref{pic8}, it is assumed that on each transversal in separate circular rings there are two symmetrically located points that differ from each other by the fourth quantum number $s=\pm 1/2$ (spin). All these points are called ``eigenvalue points'' of Polygonfl\"{a}che, and their fours are the eigenvalues of the quantum system. The system of eigenvalues is distributed on the surface as follows: on the bottom sheet $n=1$ there are two points of eigenvalues $n=1$, $l=0$, $m=0$, $s=\pm 1/2$. There are 8 dots on the second sheet: $n=2$, $l=0$, $m=0$, $s=\pm 1/2$; $l=1$, $m=0,\pm 1$, $s=\pm 1/2$. There are 18 dots on the third sheet. In general, the sheet $n=\nu$ contains $2\nu^2$ points of eigenvalues. At the same time, \textit{a given sheet $n$ contains rings from $l=0$ to $l=n-1$, and in each ring with the number $l$ there are $2l+1$ transversals, so that the plane $n$ contains $\sum^{n-1}_{l=0}(2l+1)$ transversals each}.

\begin{figure}[ht] %
\centering
\vspace{-0.5cm}
\includegraphics[width=15cm]{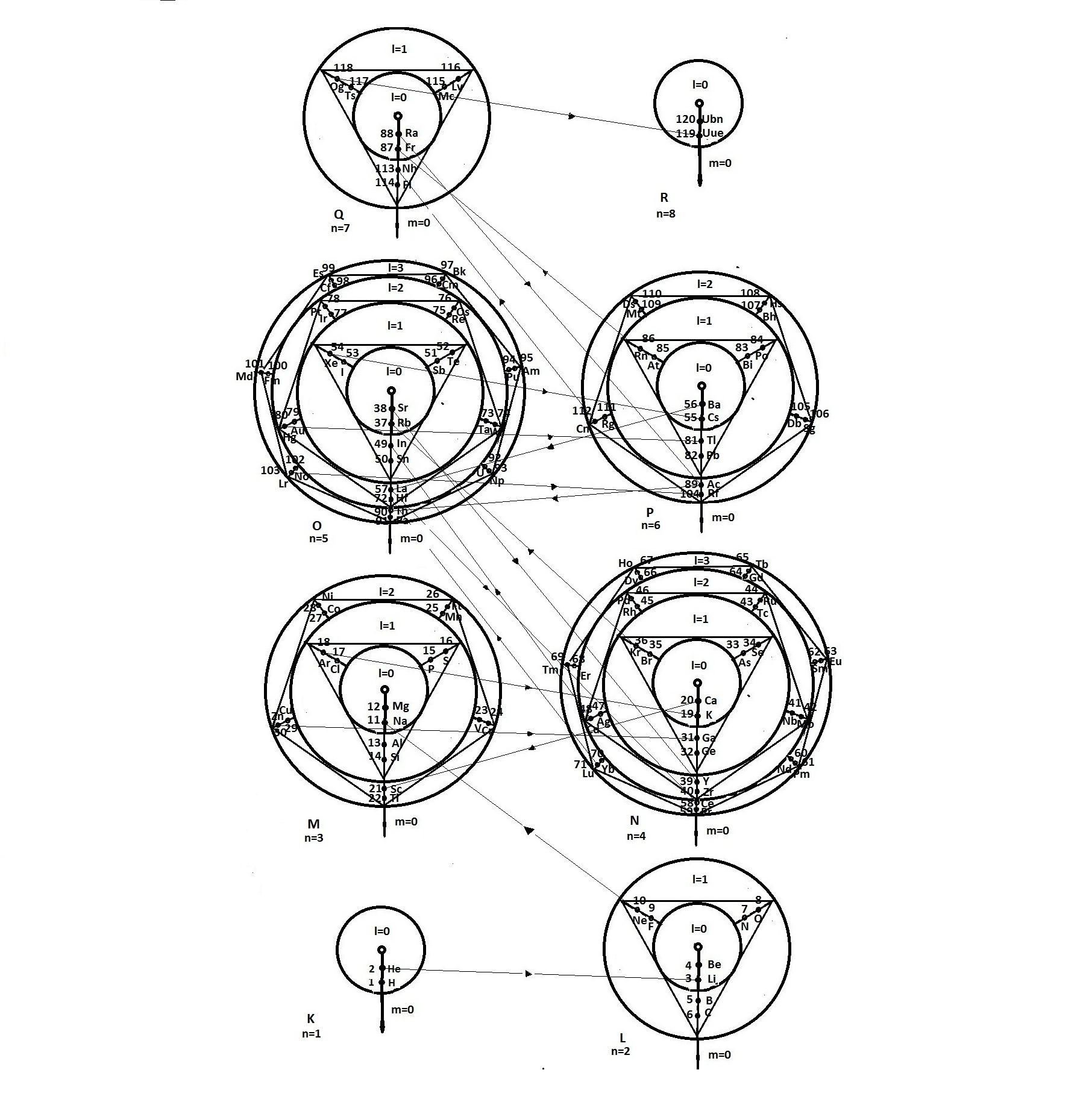}\\
\caption{Polygonfl\"{a}che and the periodic table.}
\label{pic9}
\end{figure}

Figure \ref{pic9} shows the application of Polygonfl\"{a}che to the periodic table of chemical elements.
In the lower sheet $n=1$ there are one- and two-electron systems (\textbf{H} and \textbf{He}), above in $n=2$ there is an eight-row sequence from lithium to neon, on the next sheet there is an eighteen-row sequence, etc. At the time of Haenzel's writing of the article \cite{Haenzel} (1942), only 94 elements were known. Taking into account modern knowledge of the periodic table, Figure \ref{pic9} shows the following extension of Polygonfl\"{a}che: 1) 24 new elements have been added, ranging from americium \textbf{Am} ($Z=95$) to oganesson \textbf{Og} ($Z=118$), which led to the expansion of sheet $n=5$ to ring $l=3$ and sheet $n=7$ to ring $l=2$; 2) added sheet $n=8$, $l=0$ containing two hypothetical elements \textbf{Uue} ($Z=119$) and \textbf{Ubn} ($Z=120$), which already lie beyond the seventh period of Mendeleev's periodic table. They belong to the $s$-subshell, which is part of the extended eight-period structure (the Seaborg table).

\section{Three-dimensional models}
Screw models occupy a special place among three-dimensional models. A spiral is a two-dimensional shape, while a screw has three dimensions. Both constructions were used in order to give a clear picture of the periodic table of elements. The advantage of both spiral and helical systems is that they form a single whole. The projection of a screw onto a plane is a spiral. The screw system provides an additional means of expressing analogies in properties and, importantly, differences. Since this advantage was initially underestimated, the screw was used less frequently than the spiral. It was only after the discovery of isotopes that some researchers came to the conclusion that the shape of the screw made it possible to solve the problem of including isotopes in the periodic table. The first screw model was the ``Telluric screw'' by Chancourtois \cite{Spronson}. Chancourtois was the first to use atomic weight to classify periodicity. He depicted the elements as a continuous spiral around a metal cylinder divided into 16 parts. The atomic weight of oxygen was taken to be 16 and used as a reference against which all other elements were compared. Tellurium was located in the center, which led to the name vis tellurique, or telluric screw. As with spiral models, screws lead to a wide variety of models, among which are the Crookes model (1898), the Emerson screw (1911), the Harkins-Hall screw (1916) and the Schaltenbrandt screw (1920).

As in the case of two-dimensional models, in this section we will limit ourselves to considering only those models that are important for the subsequent presentation. The first such model is the three-dimensional Finke system, which, like a screw in relation to a spiral, provides an additional means of expressing analogies in properties (the Bayley-Thomsen-Bohr lines).

Within the framework of the group-theoretic description of a periodic system, a three-dimensional model is constructed as a weight diagram of a conformal group $\SO(4,2)$. This diagram is known as the Wulfman \textit{baruton} \cite{Wulf78}. Since $\mathfrak{so}(4,2)$ is an algebra of the third rank, the weight diagram ($\SO(4,2)$-tower) is defined in a three-dimensional weight space in which three generators act as coordinate axes forming the Cartan subalgebra $\fK\subset\mathfrak{so}(4,2)$.

\subsection{The three-dimensional Finke system}\label{sec3}
\begin{figure}[ht] %
\centering
\vspace{-0.5cm}
\includegraphics[width=16cm]{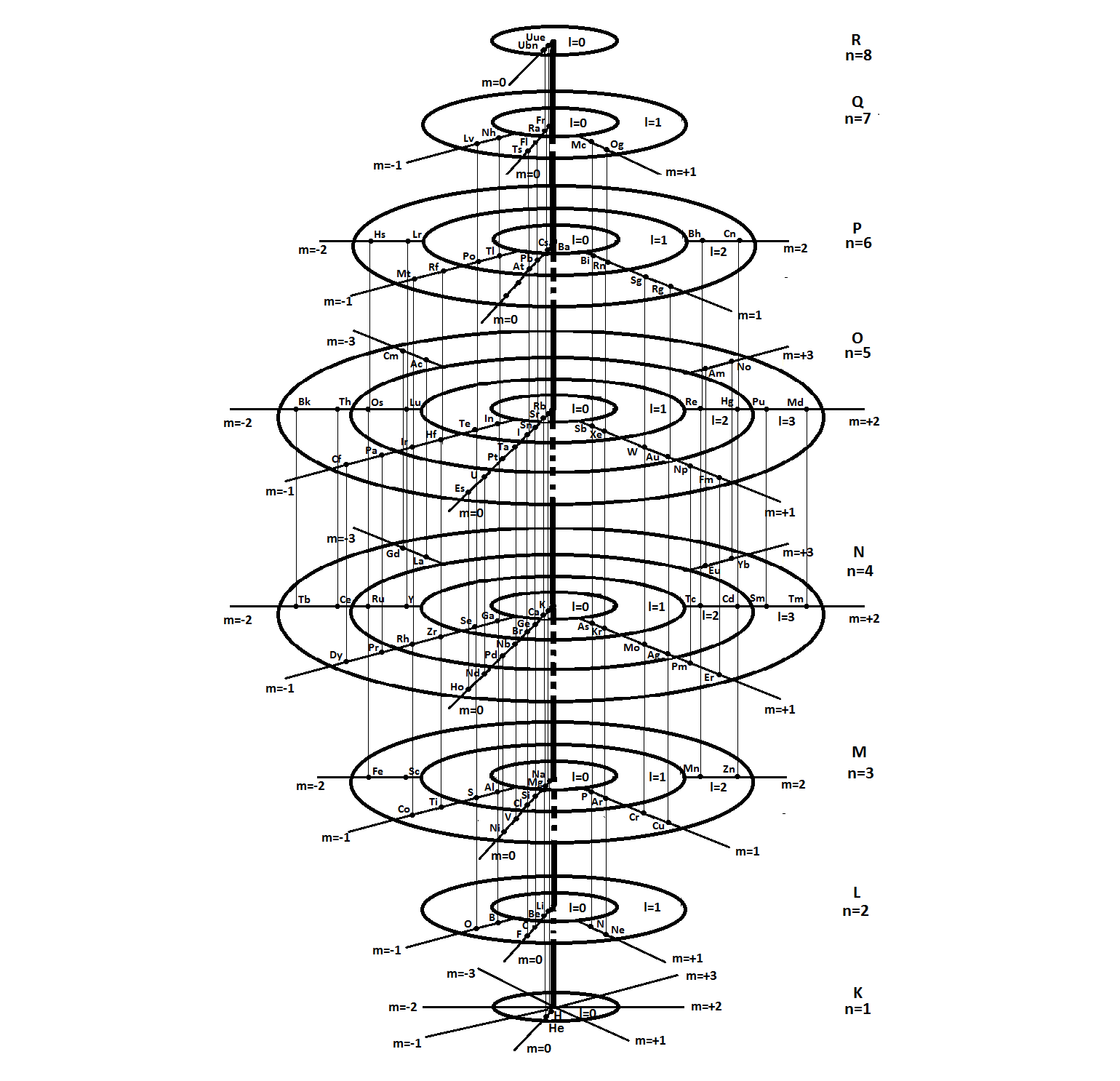}\\
\caption{The three-dimensional Finke system.}
\label{pic10}
\end{figure}

In 1943, the Zeitschrift f\"{u}r Physik published an article by Wilhelm Finke \cite{Finke}, devoted to remarks on Haenzel Polygonfl\"{a}che. First, Finke brings Polygonfl\"{a}che in line with Madelung's rule. Secondly, he pushes the Haenzel circles in space, thereby forming a three-dimensional representation of the periodic table (see Figure \ref{pic10}).
Unlike models based on the principle of increasing atomic weight, the system of elements based on a regular sequence of quantum numbers does not contain elements in order of increasing atomic numbers; thus, in many cases, inner orbits are filled before outer orbits are completed. In the Finke three‑dimensional system, the principal quantum numbers $n=1, 2, \ldots, 8$ are arranged vertically and determine the height of the levels on which concentric circles (Haenzel circles and rings, considered by Finke in a polar coordinate system) are located. The azimuthal quantum numbers $l=0, 1, 2, 3$ are the radii of these circles. The magnetic quantum numbers $m=3, 2, 1, 0, -1, -2, -3$ determine the directions in which the elements are arranged on the circles. The spin quantum numbers $s=+1/2, -1/2$ indicate whether the element is inside the standard circles or outside them. Thus, a kind of ``geometry of the periodic system'' emerges, based on the order structure of the quantum numbers. Among the main advantages of the three-dimensional representation, it should be noted the appearance of a graphical connection between homologous elements (Bayley-Thomsen-Bohr lines). However, this loses the order of filling the quantum levels (Haenzel circles and rings) of the periodic system, which in Polygonfl\"{a}che is carried out using directional lines (see Figure \ref{pic9}). In this regard, both systems (Haenzel and Finke) should be considered complementary. As in the case of Polygonfl\"{a}che, elements unknown at the time of 1943 were added to the Finke system in Figure \ref{pic10}, i.e. the circles $O$ and $Q$ were expanded, and the circle $R$ with hypothetical elements was added.

\subsection{Conformal group and periodic system}
In 1908, H. Bateman and E. Cunningham proposed the concept of the conformal group of space-time \cite{BK08}. They proved that the conformal group is the largest group of transformations that leave Maxwell's equations structurally invariant. The conformal group occurs in modern physics in a wide variety of situations (from atomic physics to quantum field theory and string theory) and is essentially as universal as the Lorentz group; there are many relativistic theories and, similarly, conformal ones. Moreover, as shown by Segal \cite{Seg51}, the Lie algebra of the inhomogeneous Lorentz group (i.e., the Poincare group) can be obtained by deformation from the conformal Lie algebra. In turn, a conformal Lie algebra is ``rigid'', i.e. it cannot be obtained by deforming another Lie algebra. By virtue of this property, a conformal algebra (the algebra of a non-compact real pseudo-orthogonal group in a six-dimensional space with the signature $(-,-,-,-,+,+)$) has a unique (complete) character and occupies a special place among other algebras.

The application of the conformal group to a periodic system begins with the work of B.G. Konopelchenko \cite{Kon72} in 1972, in which the Fock representation $F$ of the spinor group $\spin(4)$ (the twofold covering group $\SO(4)$) is expanded to the representation $F^+$ of the conformal group. In the same year, 1972, an article by A.O. Barut \cite{Bar72} appeared on the group structure of the periodic table in the framework of the conformal group $\SO(4,2)$.

A special pseudo-orthogonal group in six dimensions, $\SO(4,2)$, corresponds to the rotation group of the six-dimensional pseudo-Euclidean space $\R^{4,2}$, or, equivalently, the set of $6\times 6$ orthogonal matrices leaving a quadratic form
\[
Q(\boldsymbol{r})=x^2_1+x^2_2+x^2_3+x^2_4-x^2_5-x^2_6=\boldsymbol{r}^T\boldsymbol{r}
\]
invariant, where $\boldsymbol{r}=\ld x_1,x_2,x_3,x_4,x_5,x_6\rd^T$.

The structure of the corresponding Lie algebra $\mathfrak{so}(4,2)$ is determined by the commutation properties of its generators $\bsL_{\alpha\beta}$. $\bsL_{\alpha\beta}$ form the basis of the algebra $\mathfrak{so}(4,2)$. The number of independent generators is easy to find: out of 36 possible combinations of indices $\alpha$ and $\beta$, six combinations disappear due to $\bsL_{\alpha\alpha}=0$, this reduces the number of generators to 30. Moreover, by virtue of $\bsL_{\alpha\beta}=-\bsL_{\beta\alpha}$, only 15 independent generators remain, the number of which can also be obtained using the formula $n(n-1)/2$. Thus,
\begin{equation}\label{LO}
\bsL\Leftrightarrow\begin{bmatrix}
0 & \bsL_{12} & \bsL_{13} & \bsL_{14} & \bsL_{15} & \bsL_{16}\\
  & 0     & \bsL_{23}  & \bsL_{24} & \bsL_{25} & \bsL_{26}\\
  &       & 0      & \bsL_{34} & \bsL_{35} & \bsL_{36}\\
  &       &        & 0     & \bsL_{45}& \bsL_{46}\\
  &       &        &       & 0       & \bsL_{56}\\
  &       &        &       &         & 0
\end{bmatrix}.
\end{equation}

The system of fifteen generators $\bsL_{\alpha\beta}$ of the algebra $\mathfrak{so}(4,2)$ satisfies the following permutation relations:
\begin{equation}\label{Commut}
\left[\bsL_{\alpha\beta},\bsL_{\gamma\delta}\right]=i\left(g_{\alpha\delta}\bsL_{\beta\gamma}+g_{\beta\gamma}\bsL_{\alpha\delta}
-g_{\alpha\gamma}\bsL_{\beta\delta}-g_{\beta\delta}\bsL_{\alpha\gamma}\right),
\end{equation}
where $\alpha,\beta,\gamma,\delta=1,\ldots,6$, $\alpha\neq\beta,\;\gamma\neq\delta$, at this point $g_{11}=g_{22}=g_{33}=g_{44}=1$, $g_{55}=g_{66}=-1$.

Let's find the maximal subset of commuting generators of the algebra $\mathfrak{so}(4,2)$. As is known, two generators commute if they do not have common indexes. It is easy to see that among the generators of the algebra $\mathfrak{so}(4,2)$, this condition is satisfied by three generators $\bsL_{12}=\sL_3$, $\bsL_{34}=\sA_3$ and $\bsL_{56}=\Delta_3$, where, in accordance with the hydrogen realization (Barut representation), $\sL_3$ is the third component of the angular momentum, $\sA_3$ is the third component of the Laplace-Runge-Lenz vector, and $\Delta_3$ is the third generator of the radial part of the hydrogen wave function. Therefore,
\[
\ld\sL_3,\sA_3\rd=\ld\sL_3,\Delta_3\rd=\ld\sA_3,\Delta_3\rd=0.
\]
The triplet $\lf\sL_3,\sA_3,\Delta_3\rf$ forms the basis of \textit{maximal abelian subalgebra} $\fK\subset\mathfrak{so}(4,2)$ (\textit{Cartan subalgebra}). $\sL_3$, $\sA_3$ and $\Delta_3$ are called \textit{Cartan generators}. The dimension of the subalgebra $\fK$ defines the \textit{rank} of the Lie algebra $\mathfrak{so}(4,2)$. As a result, all root and weight diagrams for $\mathfrak{so}(4,2)$ will be three-dimensional.

Generators $\sL_3$, $\sA_3$, $\Delta_3$ form the basis of a three-dimensional orthogonal system and are located at the origin of the root diagram. Along with the remaining 12 \textit{Weyl generators} $\bsK_\pm$, $\bsJ_\pm$, $\bsT_\pm$, $\bsS_\pm$, $\bsP_\pm$, $\bsQ_\pm$, which obtained in the Yao basis (for more details, see \cite{Var2402,Var2501}), they form \textit{Cartan-Weyl basis} for algebra $\mathfrak{so}(4,2)$:
\begin{equation}\label{CWbasis1}
\lf\sL_3,\sA_3,\Delta_3,\bsK_+,\bsK_-,\bsJ_+,\bsJ_-,\bsT_+,\bsT_-,\bsS_+,\bsS_-,\bsP_+,\bsP_-,\bsQ_+,\bsQ_-\rf.
\end{equation}
The following root system is associated with basis (\ref{CWbasis1}):
\[
\boldsymbol{\alpha}(\bsK_+)=(+1,+1,0),\quad\boldsymbol{\alpha}(\bsT_+)=(+1,0,+1),
\quad\boldsymbol{\alpha}(\bsP_+)=(0,+1,+1),
\]
\[
\boldsymbol{\alpha}(\bsK_-)=(-1,-1,0),\quad\boldsymbol{\alpha}(\bsT_-)=(-1,0,-1),
\quad\boldsymbol{\alpha}(\bsP_-)=(0,-1,-1),
\]
\[
\boldsymbol{\alpha}(\bsJ_+)=(-1,+1,0),\quad\boldsymbol{\alpha}(\bsS_+)=(-1,0,+1),
\quad\boldsymbol{\alpha}(\bsQ_+)=(0,-1,+1),
\]
\[
\boldsymbol{\alpha}(\bsJ_-)=(+1,-1,0),\quad\boldsymbol{\alpha}(\bsS_-)=(+1,0,-1),
\quad\boldsymbol{\alpha}(\bsQ_-)=(0,+1,-1),
\]
\[
\boldsymbol{\alpha}(\sL_3)=(0,0,0),\quad\boldsymbol{\alpha}(\sA_3)=(0,0,0),
\quad\boldsymbol{\alpha}(\Delta_3)=(0,0,0).
\]

\begin{figure}[ht] %
\centering
\includegraphics[width=10cm]{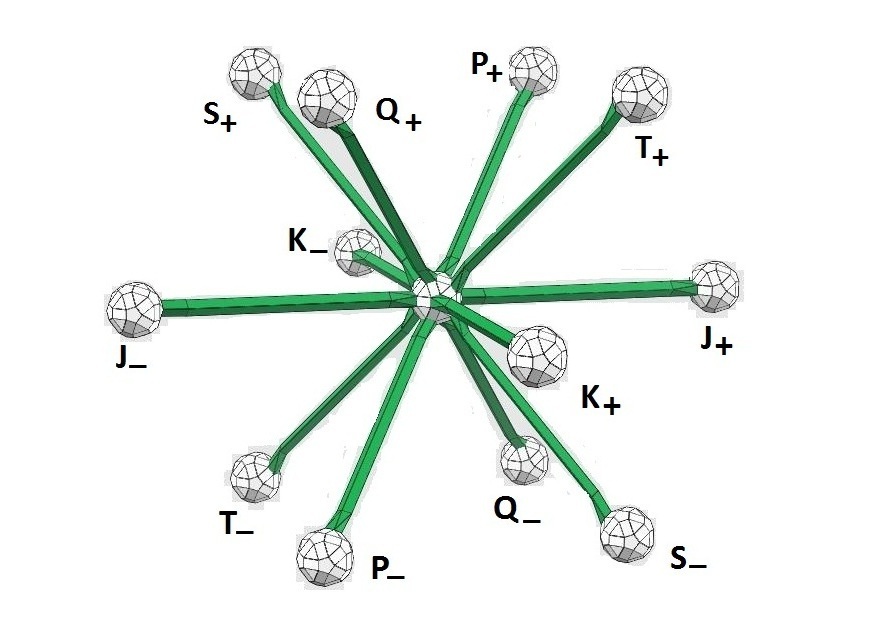}\\
\caption{The root diagram of the Lie algebra $\mathfrak{so}(4,2)$, constructed in the Zometool system. Twelve Weyl generators form the vertices of a cuboctahedron in three-dimensional space.}
\label{pic6}
\end{figure}

Thus, the representation of 15 generators on the root diagram of the algebra $\mathfrak{so}(4,2)$ consists of three Cartan generators, and three squares in three perpendicular planes formed by 12 Weyl generators. The vertices (Weyl generators) form a \textit{cuboctahedron}. The root diagram of the algebra $\mathfrak{so}(4,2)$ in the form of a cuboctahedron is shown in Figure \ref{pic6}.

\section{Fourth dimension}
Returning to the Haenzel and Finke systems, we see that in both systems the first three quantum numbers $n$, $l$ and $m$ have a clear geometric representation, originally borrowed by Bohr in his planetary model of the atom from celestial mechanics (radial and azimuthal motions). In contrast, the fourth quantum number $s$ (spin) on a plane (Polygonfl\"{a}che) or in space (Finke system) has an obviously artificial representation in the form of two points on transversals. All this suggests that the concept of spin does not fit into a three-dimensional representation. Therefore, all attempts to give a mechanical interpretation of spin within the framework of three-dimensional space were unsuccessful (for example, the original Uhlenbeck-Goudsmit idea of a spinning top). \textit{Spin is an object of the four-dimensional world}, or, perhaps more correctly, -- \textit{the effect of the fourth dimension}. In 1971, V.A. Fock, in his work \cite{Fock71}, posed the main question for the doctrine of the principle of periodicity and the theory of the periodic system: ``Do the properties of atoms and their constituent parts fit into the framework of purely spatial representations, or do we need to somehow expand the concepts of space and spatial symmetry in order to accommodate the inherent properties of atoms and their components?'' \cite[P.~108]{Fock71}. Obviously, by spatial representations and symmetries, Fock means the usual three-dimensional Euclidean space in which the Bohr model is implemented. At the end of the article \cite{Fock71} Fock himself answers the question he posed: ``Purely spatial degrees of freedom of an electron are not enough to describe the properties of the electron shell of an atom and it is necessary to go beyond purely spatial concepts in order to express the laws that underlie the periodic table. The electron's new degree of freedom, its spin, makes it possible to describe properties of physical systems that are alien to classical concepts'' \cite[P.~116]{Fock71}.

Thus, we come to the need to define a four-dimensional representation for an adequate description of spin, which includes all four degrees of freedom ($n,l,m,s$) in a single way.

\subsection{The concept of spin}
As is known, the concept of spin was introduced by Pauli in 1925, explaining the doublet structure of the spectrum of alkali metals (the anomalous Zeeman effect): ``The doublet structure of the alkali spectra, as well as the violation of the Larmor theorem are, according to this point of view, a result of a classically not describable two-valuedness of the quantum-theoretical properties of the valence electron'' \cite{Pauli25}. Later, Van der Waerden noted that this ``\textit{\textbf{classically non-describable two-valuedness}}'' of the electron we call spin \cite[P. 215]{Waerden}. From this it can be seen that the concept of spin arose from the analysis of a spectroscopic problem related to the structure of the periodic system of chemical elements.

Strictly speaking, what Pauli introduced in 1925 was not spin itself
but its spectroscopic precursor: the classically non-describable
two-valuedness of the quantum-theoretical properties of the electron.
The kinematic interpretation of this two-valuedness as an intrinsic
angular momentum was proposed in the same year by Uhlenbeck and
Goudsmit, and it is precisely this mechanical reading that meets with
the difficulties discussed below. The group-theoretic scheme developed
in what follows does not rely on this mechanical interpretation: in
it, spin enters as the eigenvalue $\sigma$ of the fourth Cartan
generator $\bsL_{78}$ of the algebra $\mathfrak{so}(4,4)$, whose
existence is dictated by the algebraic structure rather than by any
classical analogue.

However, to this day, 100 years later, spin remains a mystery. All attempts to connect spin with three-dimensional mechanical representations proved unsuccessful. Spin is the fourth degree of freedom, which cannot be described by the classical kinematic model in three dimensions. The concept of spin requires the introduction of a fourth dimension for its adequate description.

The four quantum numbers $n$, $l$, $m$, $s$ define four degrees of freedom. The first three quantum numbers $n$, $l$, $m$ have a clear geometric interpretation in Haenzel's Polygonfl\"{a}che \cite{Haenzel}  and the three-dimensional Finke system \cite{Finke}, see also \cite{Var2501}. However, the fourth quantum number $s$ (spin) goes beyond the three-dimensional representation and requires the introduction of a fourth dimension for its adequate description. In the Haenzel and Finke systems, spin is artificially accounted for as points on the transversals. This clearly shows that the concept of spin does not fit into three-dimensional space, and all three-dimensional mechanical interpretations (like the Goudsmit-Uhlenbeck spinning top) are unable to describe spin by definition. As V.A. Fock argued \cite{Fock71}, \textit{spin is not a mechanical concept}. V.A. Fock noted: ``The word ``spin'' literally means ``spinning''; the name came about because the operators related to this degree of freedom can be formally interpreted as operators of the intrinsic angular momentum of the electron. This does not mean, however, that an electron can be likened to a spinning top or a rotating ball, etc.; mechanical comparisons are decidedly unsuitable here... spin is not a mechanical concept'' \cite[P.~111]{Fock71}.

The theory of groups allows us to connect spin with the fourth dimension. Thus, according to the group-theoretic description of the periodic table \cite{Fet16,Bar72,Var1801}, the first three quantum numbers $n$, $l$, and $m$ correspond to the eigenvalues $\nu$, $\lambda$, and $\mu_\lambda$ of the generators $\bsL_{56}$, $\bsL_{12}$ and $\bsL_{34}$ forming the Cartan subalgebra $\fK$ of the Lie algebra $\mathfrak{so}(4,2)$ of the conformal group $\SO(4,2)$. $\mathfrak{so}(4,2)$ is a Lie algebra of the third rank, therefore all root and weight diagrams of this algebra are three-dimensional systems. An adequate description of spin in the framework of a group-theoretic scheme requires a transition to a fourth-rank Lie algebra. Such an algebra is $\mathfrak{so}(4,4)$ -- the Lie algebra of the rotation group $\SO(4,4)$ of the eight-dimensional pseudo-Euclidean space $\R^{4,4}$.

The proposed $\mathfrak{so}(4,4)$-based description should also be placed
within the broader debate on the status of symmetry in the periodic
system. Thyssen and Ceulemans~\cite{ThyssenCeulemans2017} distinguish
between two methodological strategies. In the \emph{atomic physics
approach} (APA), the symmetry group is derived from the Hamiltonian
of a known quantum system --- the classical examples being the
Fock--Bargmann treatment of the hydrogen atom and the harmonic
oscillator. In the \emph{elementary particle approach} (EPA), modeled
on Gell-Mann's eightfold way, no Hamiltonian is available, and the
symmetry group is instead postulated on the basis of the empirical
regularities of the system. The present construction belongs to the
EPA line: the elements are treated as states of a single quantum
system (the baruton, in Wulfman's terminology), rather than as systems
of interacting electrons. Within this paradigm, the fourth Cartan
generator $\bsL_{78}$ is not a fitting device for the Madelung order;
it is dictated by the two-valuedness of the alkali doublets, while the
$(n+\ell, n)$ hierarchy emerges from the representation structure.

This position gains additional weight in the light of the critique of
the reductive program developed by Scerri~\cite{Scerri}. As Scerri
emphasizes, the Madelung rule, in spite of its empirical success, has
never been derived from first principles: about twenty elements
exhibit anomalous ground-state configurations (Cr and Cu being the
classical examples), and even state-of-the-art calculations of atomic
structure rely on basis sets that the theory does not generate
itself~\cite{Scerri}. The EPA scheme developed below is complementary
to this critique. It does not claim a deductive derivation of the
order of filling from a microscopic Hamiltonian; rather, it provides a
uniform algebraic framework in which the $(n+\ell, n)$ hierarchy and
the spin degeneracy appear as manifestations of one and the same
representation. In this respect the EPA status of the model parallels
the historical role of the eightfold way, which pointed to an
underlying hadronic dynamics before the quark hypothesis made it
explicit: the group-theoretic scheme may likewise be read as pointing
toward a future dynamical (APA) justification of the periodic system.

We also note that the left-step convention adopted in this work
(Sect.~2.1), in which the $f$-block is terminated at Yb and Lu opens
the $5d$ series, corresponds to the group~$3=\mathrm{Lu/Lr}$
assignment. This choice follows Janet's original construction and has
been extensively discussed in the recent debate on the affiliation of
group~3~\cite{Scerri}.

\subsection{The group $\SO(4,4)$}
A special pseudo-orthogonal group in eight dimensions, $\SO(4,4)$, corresponds to the rotation group of the eight-dimensional pseudo-Euclidean space $\R^{4,4}$, or, equivalently, the set of $8\times 8$ orthogonal matrices leaving a quadratic form
\[
Q(\boldsymbol{r})=x^2_1+x^2_2+x^2_3+x^2_4-x^2_5-x^2_6-x^2_7-x^2_8=\boldsymbol{r}^T\boldsymbol{r},
\]
where $\boldsymbol{r}=\ld x_1, x_2,x_3,x_4,x_5,x_6,x_7, x_8\rd^T$, invariant.

The structure of the corresponding Lie algebra $\mathfrak{so}(4,4)$ is determined by the commutation properties of its generators $\bsL_{\alpha\beta}$. $\bsL_{\alpha\beta}$ form the basis of the algebra $\mathfrak{so}(4,4)$. The number of independent generators is easy to find: out of 64 possible combinations of the indices $\alpha$ and $\beta$, eight combinations disappear by virtue of $\bsL_{\alpha\alpha}=0$, this reduces the number of generators to 56. Moreover, by virtue of $\bsL_{\alpha\beta}=-\bsL_{\beta\alpha}$ only 28 independent generators remain. Thus,
\begin{equation}\label{LO2}
\bsL\Leftrightarrow\begin{bmatrix}
0 & \bsL_{12} & \bsL_{13} & \bsL_{14} & \bsL_{15} & \bsL_{16} & \bsL_{17} & \bsL_{18}\\
  & 0     & \bsL_{23}  & \bsL_{24} & \bsL_{25} & \bsL_{26} & \bsL_{27} & \bsL_{28}\\
  &       & 0      & \bsL_{34} & \bsL_{35} & \bsL_{36} & \bsL_{37} & \bsL_{38}\\
  &       &        & 0     & \bsL_{45}& \bsL_{46} & \bsL_{47} & \bsL_{48}\\
  &       &        &       & 0       & \bsL_{56} & \bsL_{57} & \bsL_{58}\\
  &       &        &       &         & 0         & \bsL_{67} & \bsL_{68}\\
  &       &        &       &         &           & 0         & \bsL_{78}\\
  &       &        &       &         &           &           & 0
\end{bmatrix}.
\end{equation}

The system of 28 generators $\bsL_{\alpha\beta}$ of the algebra $\mathfrak{so}(4,4)$ satisfies the permutation relations of the form (\ref{Commut}), where $\alpha,\beta,\gamma,\delta=1,\ldots,8$, $\alpha\neq\beta,\;\gamma\neq\delta$, while $g_{11}=g_{22}=g_{33}=g_{44}=1$, $g_{55}=g_{66}=g_{77}=g_{88}=-1$. Thus, we have a 28-dimensional Lie algebra $\mathfrak{so}(4,4)$.

In turn, the maximal subset of commuting generators of the algebra $\mathfrak{so}(4,4)$ consists of four generators
\begin{equation}\label{Cartan}
\bsL_{12},\;\bsL_{34},\;\bsL_{56},\;\bsL_{78}.
\end{equation}
The four generators $\lf\bsL_{12},\bsL_{34},\bsL_{56},\bsL_{78}\rf$ form a basis for the Cartan subalgebra $\fK\subset\mathfrak{so}(4,4)$. As is known, the dimension of the subalgebra $\fK$ defines the \textit{rank} of the Lie algebra, hence $\mathfrak{so}(4,4)$ is a Lie algebra of the fourth rank. Thus, all root and weight diagrams for $\mathfrak{so}(4,4)$ will be four-dimensional.

\begin{figure}[ht] %
\centering
\includegraphics[width=11cm]{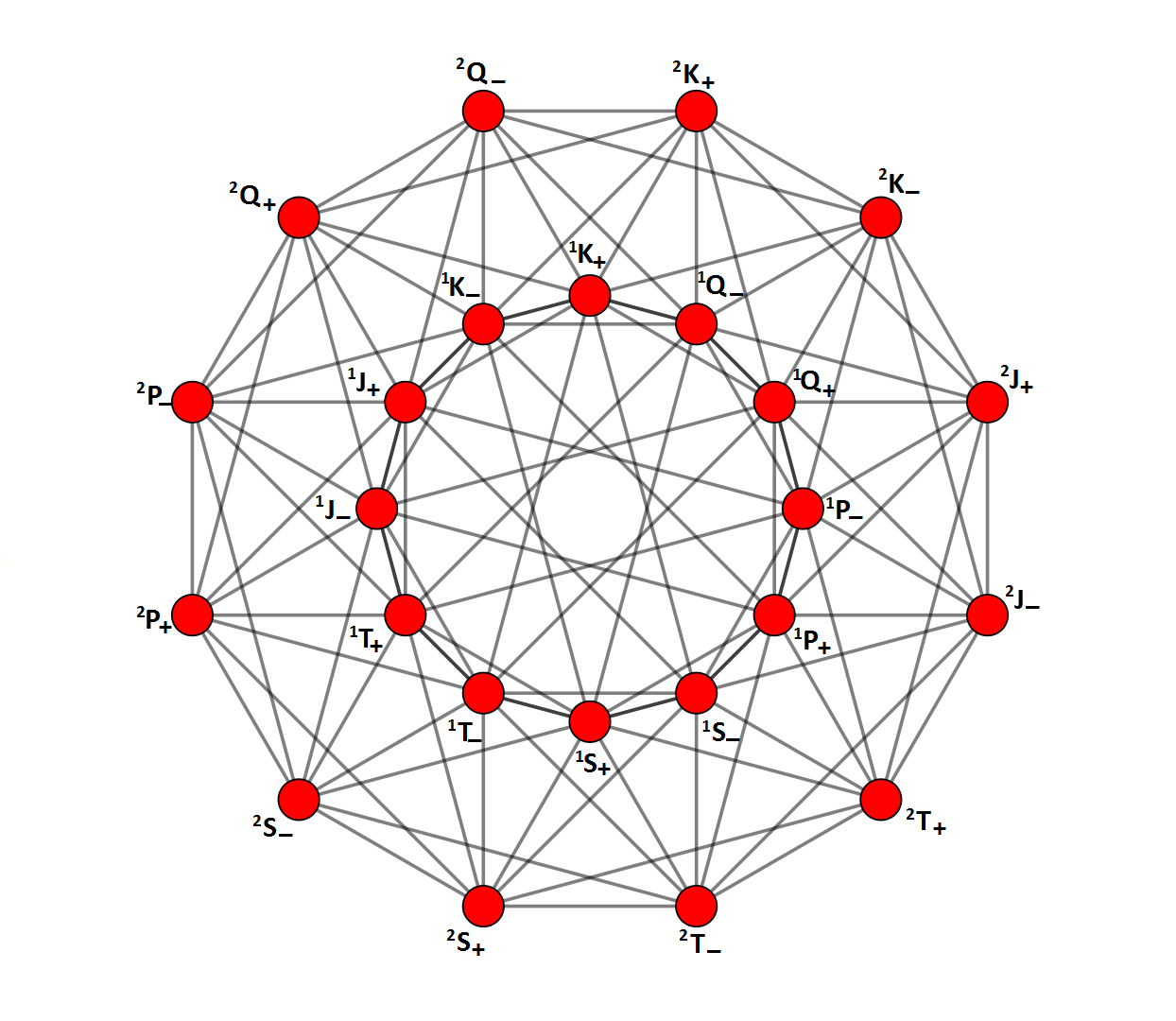}\\
\caption{Root diagram of the Lie algebra $\mathfrak{so}(4,4)$. Weyl generators form the vertices of a 24-cell (octaplex) in four-dimensional space. The figure shows an orthogonal projection of the octaplex onto a two-dimensional plane.}
\label{pic_Octaplex}%
\end{figure}

The \textit{Cartan-Weyl basis} of the algebra $\mathfrak{so}(4,4)$ contains 28 generators,
\begin{multline}
\left\{\bsL_{12},\bsL_{34},\bsL_{56},\bsL_{78},{}^1\bsK_+,{}^1\bsK_-,{}^1\bsJ_+,{}^1\bsJ_-,{}^1\bsT_+,{}^1\bsT_-,
{}^1\bsS_+,{}^1\bsS_-,{}^1\bsP_+,{}^1\bsP_-,{}^1\bsQ_+,{}^1\bsQ_-,\right.\\
\left.{}^2\bsK_+,{}^2\bsK_-,{}^2\bsJ_+,{}^2\bsJ_-,{}^2\bsT_+,{}^2\bsT_-,
{}^2\bsS_+,{}^2\bsS_-,{}^2\bsP_+,{}^2\bsP_-,{}^2\bsQ_+,{}^2\bsQ_-\right\},\label{CWbasis}
\end{multline}
including 4 Cartan generators and 24 Weyl generators (for more details, see \cite{Var2501a,Var2501}). Thus, the root diagram of the algebra $\mathfrak{so}(4,4)$ is defined in a four-dimensional weight space whose coordinate axes are the Cartan generator axes, and the 24 Weyl generator axes form a regular polyhedron in four-dimensional space. Figure \ref{pic_Octaplex} shows the root diagram of $\mathfrak{so}(4,4)$ as a 24-cell. A 24-cell or \textit{octaplex} (other names: polyoctahedron, icositetrachoron) is the convex regular self-dual polyhedron (polytope) in four-dimensional space. The octaplex contains 24 vertices, 96 edges, 96 triangular faces, and 24 octahedral cells with six meeting at each vertex, and three at each edge. The symmetry group $F_4$ (Coxeter group \cite{Cox}) of this polyhedron has the order 1152. An octaplex is the only self-dual regular polytope of dimension greater than 2 that is not a simplex. This is the reason for the uniqueness of the octaplex: unlike the other five regular four-dimensional polyhedra (pentachoron, tesseract, hexadecachoron, hypericosahedron, hyperdodecahedron), it has no analogue among the five Platonic solids (regular three-dimensional polyhedra). The three-dimensional orthographic projection of the octaplex is a \textit{cuboctahedron} (one of the 13 Archimedean solids). This important geometric fact has an algebraic formulation within $\mathfrak{so}(4,4)$, since the root diagram of the subalgebra $\mathfrak{so}(4,2)]\subset\mathfrak{so}(4,4)$ is represented by a cuboctahedron (see Figure \ref{pic6}). It should be noted that the four-dimensional space contains the largest number of different types of regular polyhedra, equal to 6. For all other $n$-dimensional spaces, for $n>4$, this number is 3.

\begin{figure}[ht] %
\centering
\includegraphics[width=8cm]{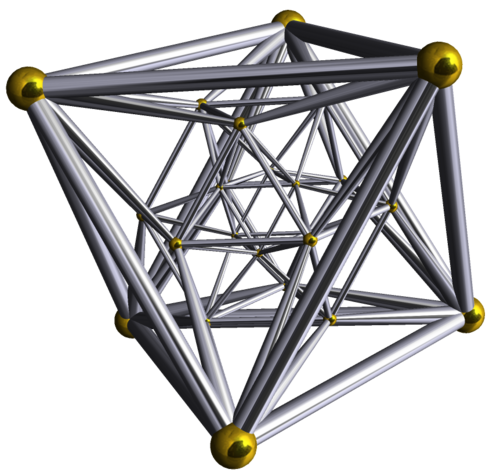}\\
\caption{Schlegel diagram: a projection (perspective) of a 24-cell into three-dimensional space.}
\label{pic_Schelegel}%
\end{figure}

Finally, the choice of the algebra $\mathfrak{so}(4,4)$ itself is not
arbitrary. The fourth Cartan generator is required to commute with all
generators of the subalgebra $\mathfrak{so}(4,2)$, so as to preserve
the conformal spectral structure, and to produce precisely a
two-valued degeneracy $\sigma=\pm 1/2$, as required by the Pauli
doublet. Among the natural extensions of $\mathfrak{so}(4,2)$, the
algebra $\mathfrak{so}(4,4)$ is the minimal fourth-rank algebra whose
Cartan subalgebra contains such a commuting generator; extensions of
higher rank would introduce additional quantum numbers, which are not
observed in the periodic system.
The projection of the octaplex onto three-dimensional space is shown by the Schlegel diagram (see Figure \ref{pic_Schelegel}).

\begin{figure}[ht] %
\centering
\includegraphics[width=\textwidth]{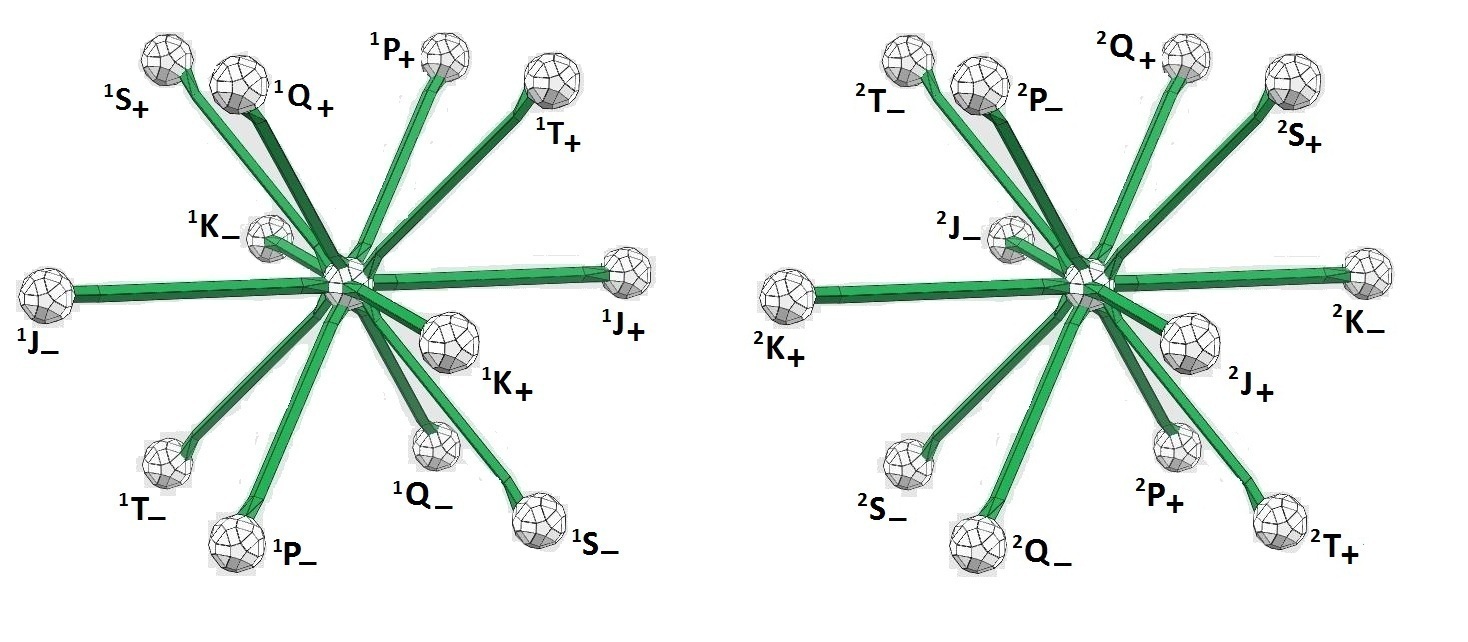}\\
\caption{Root diagrams (cuboctahedra) of split bases (\ref{IB1}) and (\ref{IB2}) of the Lie algebra $\mathfrak{so}(4,4)$.}
\label{pic2}%
\end{figure}

The fourth generator $\bsL_{78}$, understood as a spin generator\footnote{The eigenvalue $\sigma$ of the generator $\bsL_{78}$ corresponds to the fourth quantum number $s$.}, commutes with all 15 generators of the subalgebra $\mathfrak{so}(4,2)$. As a consequence, the Cartan-Weyl basis (\ref{CWbasis}), under the action of $\bsL_{78}$, splits into two structurally identical bases
\begin{multline}\label{IB1}
\left\{{}^1\bsK_3,{}^1\bsJ_3,{}^1\bsT_0,{}^1\bsS_0,{}^1\bsP_0,{}^1\bsQ_0,{}^1\bsK_+,{}^1\bsK_-,\right.\\
\left.{}^1\bsJ_+,{}^1\bsJ_-,
{}^1\bsT_+,{}^1\bsT_-,{}^1\bsS_+,{}^1\bsS_-,{}^1\bsP_+,{}^1\bsP_-,{}^1\bsQ_+,{}^1\bsQ_-\right\},
\end{multline}
\begin{multline}\label{IB2}
\left\{{}^2\bsK_3,{}^2\bsJ_3,{}^2\bsT_0,{}^2\bsS_0,{}^2\bsP_0,{}^2\bsQ_0,{}^2\bsK_+,{}^2\bsK_-,\right.\\
\left.{}^2\bsJ_+,{}^2\bsJ_-,
{}^2\bsT_+,{}^2\bsT_-,{}^2\bsS_+,{}^2\bsS_-,{}^2\bsP_+,{}^2\bsP_-,{}^2\bsQ_+,{}^2\bsQ_-\right\},
\end{multline}
each of which is isomorphic to the Yao basis \cite{Yao1} for the group algebra of the spinor group $\spin_+(4,2)\simeq\SU(2,2)$, where $\SU(2,2)$ is a twofold covering of the conformal group $\SO(4,2)$. The bases (\ref{IB1}) and (\ref{IB2}) define two root systems
\begin{equation}\label{RS1}
\ar\left.
\begin{array}{ccc}
\boldsymbol{\alpha}({}^1\bsK_+)=(+1,+1,0),&\;\boldsymbol{\alpha}({}^1\bsT_+)=(+1,0,+1),&
\;\boldsymbol{\alpha}({}^1\bsP_+)=(0,+1,+1),\\
\boldsymbol{\alpha}({}^1\bsK_-)=(-1,-1,0),&\;\boldsymbol{\alpha}({}^1\bsT_-)=(-1,0,-1),&
\;\boldsymbol{\alpha}({}^1\bsP_-)=(0,-1,-1),\\
\boldsymbol{\alpha}({}^1\bsJ_+)=(-1,+1,0),&\;\boldsymbol{\alpha}({}^1\bsS_+)=(-1,0,+1),&
\;\boldsymbol{\alpha}({}^1\bsQ_+)=(0,-1,+1),\\
\boldsymbol{\alpha}({}^1\bsJ_-)=(+1,-1,0),&\;\boldsymbol{\alpha}({}^1\bsS_-)=(+1,0,-1),&
\;\boldsymbol{\alpha}({}^1\bsQ_-)=(0,+1,-1),\\
\end{array}\right\}
\end{equation}
\begin{equation}\label{RS2}
\ar\left.
\begin{array}{ccc}
\boldsymbol{\alpha}({}^2\bsK_+)=(+1,-1,0),&\;\boldsymbol{\alpha}({}^2\bsT_+)=(+1,0,-1),&
\;\boldsymbol{\alpha}({}^2\bsP_+)=(0,+1,-1),\\
\boldsymbol{\alpha}({}^2\bsK_-)=(-1,+1,0),&\;\boldsymbol{\alpha}({}^2\bsT_-)=(-1,0,+1),&
\;\boldsymbol{\alpha}({}^2\bsP_-)=(0,-1,+1),\\
\boldsymbol{\alpha}({}^2\bsJ_+)=(+1,+1,0),&\;\boldsymbol{\alpha}({}^2\bsS_+)=(+1,0,+1),&
\;\boldsymbol{\alpha}({}^2\bsQ_+)=(0,+1,+1),\\
\boldsymbol{\alpha}({}^2\bsJ_-)=(-1,-1,0),&\;\boldsymbol{\alpha}({}^2\bsS_-)=(-1,0,-1),&
\;\boldsymbol{\alpha}({}^2\bsQ_-)=(0,-1,-1),\\
\end{array}\right\}
\end{equation}
\[
\boldsymbol{\alpha}(\sL_3)=(0,0,0),\quad\boldsymbol{\alpha}(\sA_3)=(0,0,0),
\;\boldsymbol{\alpha}(\Delta_3)=(0,0,0).
\]
Graphically, the root systems (\ref{RS1}) and (\ref{RS2}) can be represented by two cuboctahedra shown in Figure\,\ref{pic2}.

\begin{figure}[ht] %
\centering
\includegraphics[width=\textwidth]{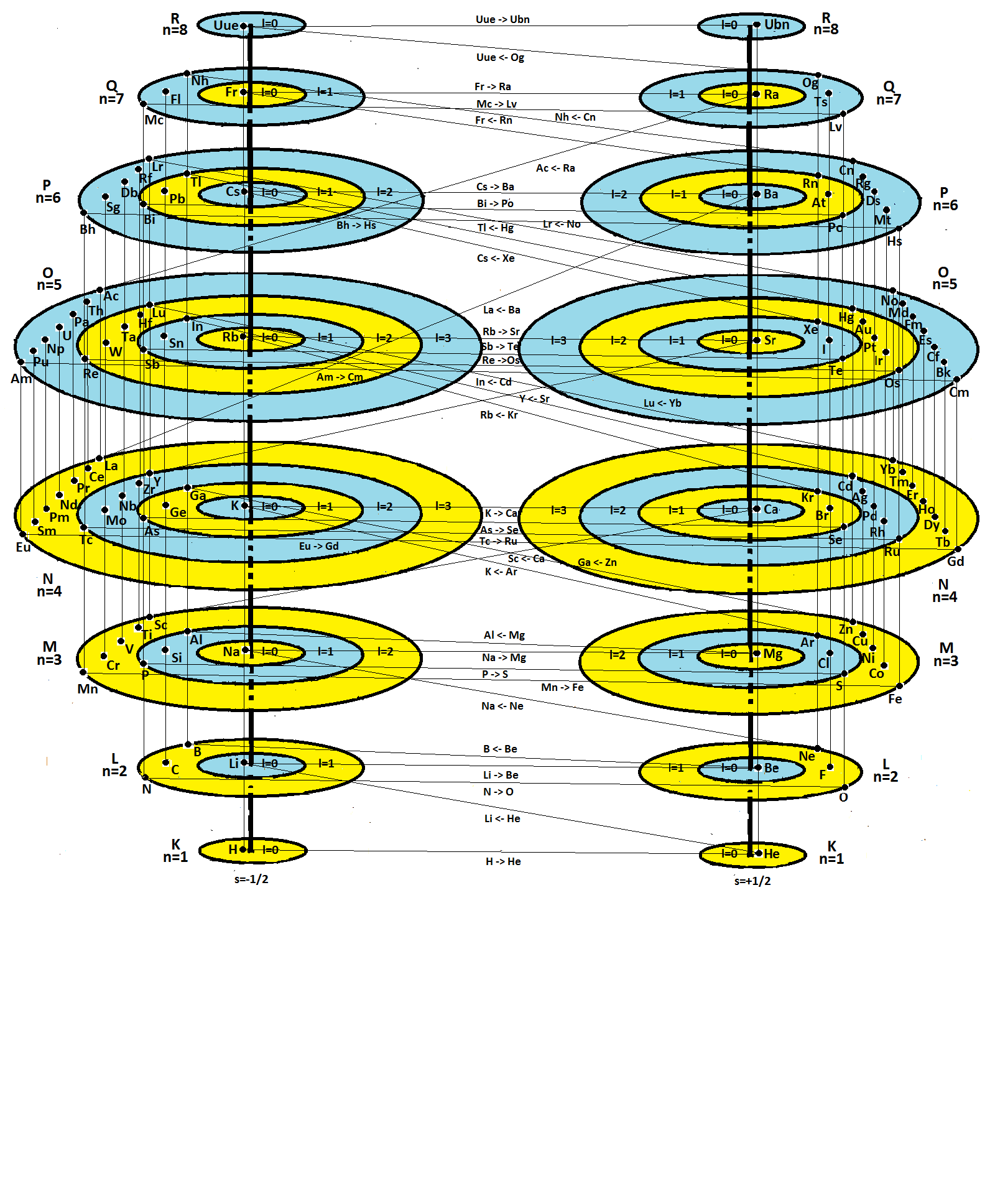}\\
\vspace{-3.5cm}
\caption{The periodic system of chemical elements in the split basis of the group algebra of the twofold covering $\spin_+(4,2)\simeq\SU(2,2)$.}
\label{pic3}%
\end{figure}

The above reduction of the root diagram of the algebra $\mathfrak{so}(4,4)$ leads to a similar reduction for the weight diagram. Figure \ref{pic3} shows two three-dimensional projections ($\SO(4,2)$-towers) of the weight diagram of the Lie algebra $\mathfrak{so}(4,4)$, corresponding to the root systems (\ref{RS1}) and (\ref{RS2}). The vertical axes of each $\SO(4,2)$-tower are formed by the eigenvalues of the Cartan generator $\boldsymbol{\Delta}_3=\bsL_{56}$, which adds a radial ladder operator to the variety. Each given floor of a $\SO(4,2)$-tower (Haenzel circle) is characterized by the main quantum number $n$. The horizontal bands (on the floors) correspond to various $l$-subshells (Haenzel rings), and the points are individual $m$-components (finite-dimensional representations of the group $\SO(4,2)$) defining the elements of the periodic table according to the Madelung rule. Rings containing elements with an odd sum of $n+l$ are indicated in yellow, respectively, rings with an even sum of $n+l$ are indicated in blue. Homologous elements are connected by vertical lines (Bayley-Thomsen-Bohr lines). Transitions between different quantum levels are indicated by directional lines (Haenzel lines). On the radial axes of the $\SO(4,2)$-towers are metals with quantum numbers ($n,l=0,s=\pm 1/2$), $n=1,2,\ldots$. On the radial axis of the $\SO(4,2)$-tower with the quantum number $s=-1/2$ (the left tower) are the alkali metals of group I (\textbf{Li}, \textbf{Na}, \textbf{K}, \textbf{Rb}, \textbf{Cs}, \textbf{Fr}, $\ldots$), respectively, on the right tower ($s=+1/2$), the radial axis is inhabited by group II alkaline earth metals (\textbf{Be}, \textbf{Mg}, \textbf{Ca}, \textbf{Sr}, \textbf{Ba}, \textbf{Ra}, $\ldots$). As we move away from the radial axes to the periphery of the Haenzel circles, the \textit{metallicity} of the elements decreases and \textit{nonmetallicity} increases, which corresponds to a movement from left to right along the period in the standard periodic table (metals $\rightarrow$ amphoteric elements $\rightarrow$ inert gases).

\begin{figure}[p] %
\centering
\includegraphics[width=\textwidth]{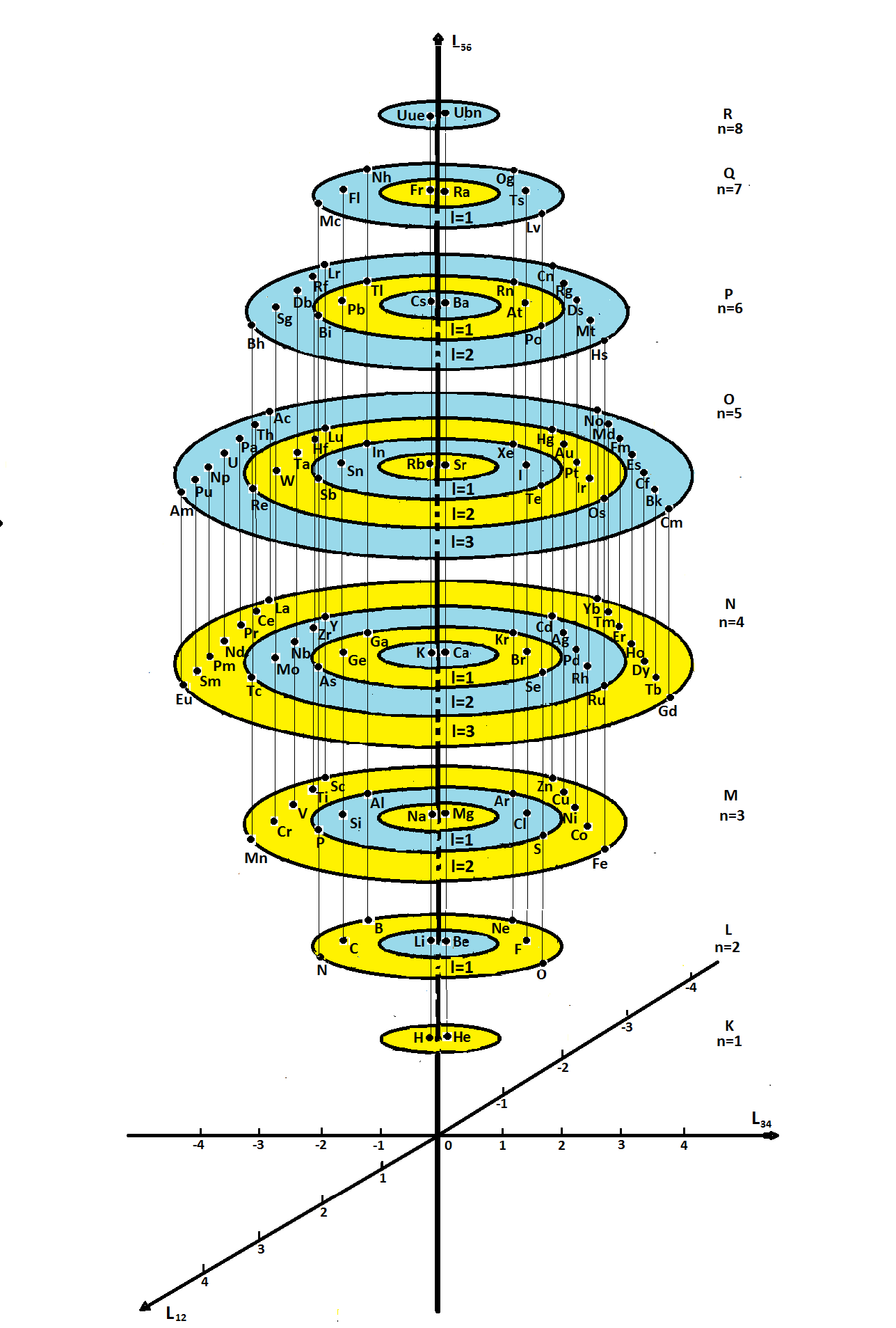}\\
\caption{The periodic table of chemical elements in the form of a combined weight diagram of split bases (\ref{IB1}) and (\ref{IB2}) of the Lie algebra $\mathfrak{so}(4,4)$.}
\label{pic5}%
\end{figure}

\begin{figure}[ht] %
\centering
\includegraphics[width=\textwidth]{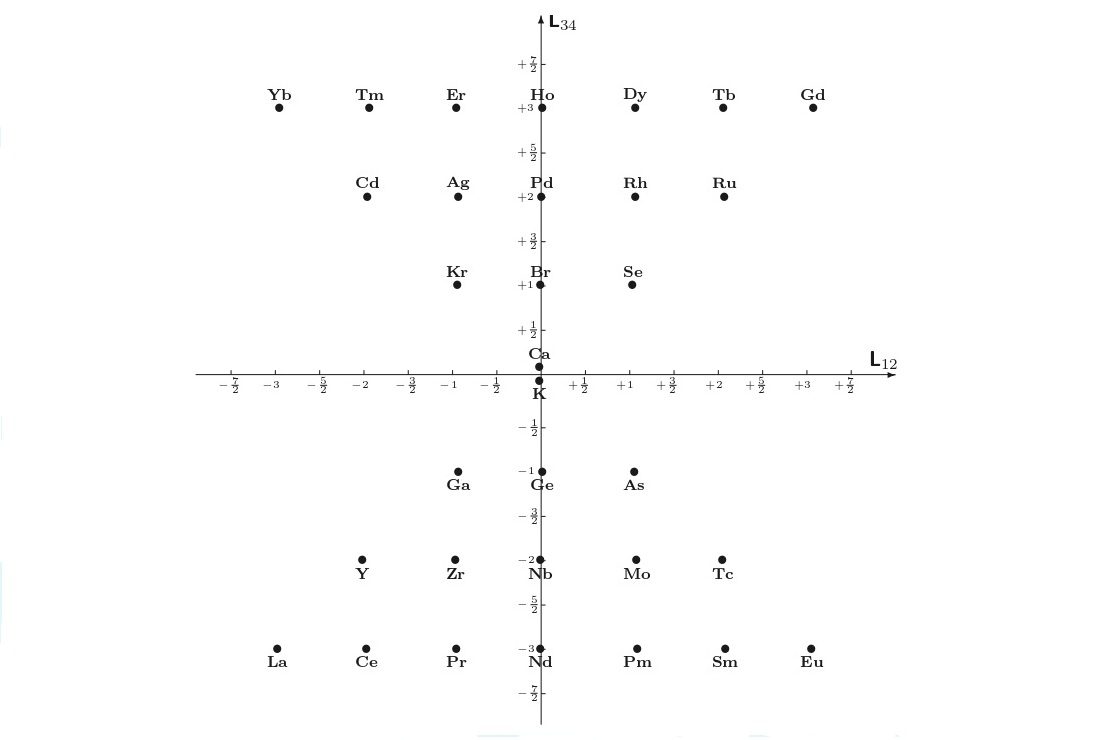}\\
\caption{The  level $n =4$: the $(3,3)$-diagram of the subalgebra $\mathfrak{so}(4)$ contains the completion of the 4th period, transition metals of the 5th period \textbf{Y}, $\ldots$, \textbf{Tc}, \textbf{Ru}, $\ldots$, \textbf{Cd}, as well as the lanthanide family \textbf{La}, \textbf{Ce}, $\ldots$, \textbf{Yb}.}
\label{multiplet_n4}%
\end{figure}

Further, Figure \ref{pic5} shows two combined three-dimensional projections ($\SO(4,2)$-towers) of the weight diagram of the Lie algebra $\mathfrak{so}(4,4)$  corresponding to the bases (\ref{IB1}) and (\ref{IB2}).
It is easy to see that on each floor of the double $\SO(4,2)$-tower shown in Figure \ref{pic5}, the structure of $(j,j)$-Fock representations of the subgroup $\SO(4)$ (the integer part of the weight diagram of the subalgebra $\mathfrak{so}(4)$, see Figure\,3 in \cite{Var2501}). The first floor ($n=1$) contains the first period, consisting of hydrogen \textbf{H} and helium \textbf{He}. \textbf{H} and \textbf{He} form a double singlet. On the floor $n=2$, the $m$-components (elements of the periodic table) form the $(1,1)$-diagram of the subalgebra $\mathfrak{so}(4)$, containing the second period: a double singlet (\textbf{Be},\textbf{Li}) and two triplets (\textbf{B},\textbf{C},\textbf{N}), (\textbf{Ne},\textbf{F},\textbf{O}). For example, on the fourth $n=4$ floor of the $\SO(4,2)$-tower, we come to the $(3,3)$-diagram of the subalgebra $\SO(4)$, which completes the filling of the 4th period with inert gas \textbf{Kr} (krypton), see Figure \ref{multiplet_n4}. $(3,3)$-diagram in Figure \ref{multiplet_n4} also contains transition metals of the 5th period from yttrium \textbf{Y} to technetium \textbf{Tc} and from ruthenium \textbf{Ru} to cadmium \textbf{Cd}. Here, within the framework of the $(3,3)$-diagram of Figure \ref{multiplet_n4}, the entire lanthanide family \textbf{La}, \textbf{Ce}, $\ldots$, \textbf{Yb} is located.
Thus, all the elements of the periodic table are grouped into a sequence of weight $\SO(4)$-diagrams of the subalgebra $\mathfrak{so}(4)$, located on eight floors of the weight diagram (double $\SO(4,2)$-tower, Figure \ref{pic5}) of the algebra $\mathfrak{so}(4,4)$.

On each floor of the left ($s=-1/2$) and right ($s=+1/2$) towers (see Figure \ref{pic3}) there are $n^2$ states, which corresponds to the dimension of representations of the subgroup $\SO(4)$, and on the floors of the combined tower (see Figure \ref{pic5}), we have implementations of weight diagrams of the algebra $\mathfrak{so}(4)$. Thus, the number of states (elements) on each floor of a combined $\SO(4,2)$-tower is determined by the Rydberg sequence $2n^2$:
\begin{equation}\label{Horizont}
2=2\cdot 1^2,\; 8=2\cdot 2^2,\; 18=2\cdot 3^2,\; 32=2\cdot 4^2,\;\ldots,
\end{equation}
 which Sommerfeld called ``cabalistic'' in his book \cite{Zommer}. Then there is \textit{period doubling} (except for the first one):
 \begin{equation}\label{Vertical}
2,\;8,\;8,\;18,\;18,\;32,\;32,\;\ldots.
\end{equation}
The first doubling (\ref{Horizont}) is sometimes called ``horizontal'' (or \textit{spin}), the second (\ref{Vertical}) is ``vertical''.

\section{Conclusion}
Thus, covering the entire history of the development of ideas about the periodic system of elements, three stages can be distinguished.  The first stage, historically the longest, starting in 1862 (the telluric screw of Chancourtois) and before the creation of quantum mechanics, consisted in the construction of two-dimensional (tabular, spiral, pyramidal) and three-dimensional (screw) models based on increasing atomic weight. Among all the models of the first stage, the left-step Janet table occupies a special place, which is a prototype for future group-theoretic studies of the third stage.

\begin{table}[ht]
\centering
\caption{Four stages in the development of models of the periodic system.}
\label{tab:stages}
\small
\setlength{\tabcolsep}{4pt}
\renewcommand{\arraystretch}{1.15}
\begin{tabularx}{\textwidth}{@{}p{2.2cm}>{\raggedright\arraybackslash}Xp{1.15cm}>{\raggedright\arraybackslash}X>{\raggedright\arraybackslash}X@{}}
\toprule
Stage & Ordering principle & Dim. & Treatment of spin & Representative models \\
\midrule
I (1862--1935) & Atomic weight & 2D--3D & Absent & Mendeleev, Meyer; spirals (Chancourtois, Hinrichs); pyramids (Bayley, Thomsen, Bohr) \\
II (1936--1970) & Order of quantum numbers & 2D--3D & Artificial (points on transversals) & Haenzel Polygonfl\"{a}che; Finke system \\
III (1971-- ) & Conformal group $\SO(4,2)$ & 3D & Absent as an independent quantum number & Rumer--Fet; Konopelchenko; Barut \\
IV (proposed) & Algebra $\mathfrak{so}(4,4)$ & 4D & $\sigma$ (eigenvalue of $\bsL_{78}$) & Present model \\
\bottomrule
\end{tabularx}
\end{table}

The second stage begins with the realization of the conceptual fact that the construction (and geometry in general) of the periodic system depends on the ordinal structure of quantum numbers. At the same time, the structure determined by the increase in atomic weight fades into the background. The iconic and defining model of this stage is the two-dimensional Haenzel Polygonfl\"{a}che \cite{Haenzel}, which was discussed in detail in section \ref{sec2}. The three-dimensional generalization of the Haenzel model is the Finke system \cite{Finke} (see section \ref{sec3}), which establishes an important correspondence between Polygonfl\"{a}che and the Madelung rule. It should be noted that, in a sense, the three-dimensionality of Polygonfl\"{a}che was already implied by Haenzel, based on the structure of the multilayer surface shown in Figure \ref{pic8}. Finke returned to this system in his subsequent works \cite{Finke44,Finke49}. Haenzel died in 1944 in occupied France~\cite{LeoBwHaenzel}. The topic of ``the geometry of the periodic system'' was forgotten for many years thereafter.

The third stage in understanding the structure of the periodic system begins with the application of group theory. As time has shown, the structure of the Lie algebra $\mathfrak{so}(4,2)$ of the conformal group $\SO(4,2)$ is the most suitable for studying the periodic table of chemical elements. The weight diagram of the $\mathfrak{so}(4,2)$ algebra is three‑dimensional, and the elements of the periodic system are associated with the nodes of the weight diagram (the Wulfman baruton \cite{Wulf78}). The first three quantum numbers $n$, $l$, $m$ are identified with the eigenvalues of the Cartan generators of the algebra $\mathfrak{so}(4,2)$, which has a third rank. However, the fourth quantum number $s$ (spin) remains outside the framework of the three‑dimensional description.

Thus, to include the quantum number $s$ in the general group‑theoretic framework, a transition to a four‑dimensional description is required. In this regard, the question arises: are there any convincing indications of the existence of higher dimensions, for example, the fourth spatial dimension? Are there any experimental facts that required the introduction of a fourth dimension to explain themselves? First, it is the so-called ``accidental'' degeneracy of the spectrum of the hydrogen atom. To explain this degeneracy, Pauli in 1926 added three components of the Laplace-Runge-Lenz vector (LRL vector) to the three components of the orbital moment. In the classical Kepler problem, the LRL vector describes the precession of an elliptical orbit. By quantizing the resulting orbital angular momentum $+$ LRL vector system, Pauli was able to describe the spectrum of hydrogen, including accidental degeneracy. It is noteworthy that this work by Pauli \cite{Pauli26} was published earlier than the famous article by Schr\"{o}dinger \cite{Sch26} on the spectrum of hydrogen, where the spectrum was obtained based on the analysis of the wave equation (Schr\"{o}dinger equation). Further, in the early 30s of the last century, Fock and Bargmann, in articles with the same name \cite{Foc35,Bar36}, showed that the Pauli construction leads to the group SO(4), i.e., to the group of rotations of the four-dimensional Euclidean space $\R^4$.

However, first of all, an additional dimension is an additional degree of freedom, the observation (registration) of which, as a rule, occurs indirectly, i.e. through the observation of phenomena that are not directly related to the concept of geometric dimension. So, in the cases mentioned above, the fourth spatial dimension appears indirectly as a cause causing accidental degeneracy in the spectrum of the hydrogen atom, as well as generating duality (spin) in the spectrum of alkali metals.

With the inclusion of the quantum number $s$ in the general group-theoretic scheme, as the eigenvalue of the fourth Cartan generator of the algebra $\mathfrak{so}(4,4)$, the fourth stage begins (the inclusion of higher dimensions) in understanding the structure of the periodic system of elements.

\bibliography{sn-bibliography}

\end{document}